\documentclass[12pt]{article}

\usepackage[margin=1in]{geometry}
\usepackage{amsmath,amssymb,bm}

\usepackage{booktabs}

\usepackage{graphicx}

\usepackage{tikz}

\usepackage{pgfplots}

\usepackage{microtype}

\usepackage{hyperref}
\usepackage{xcolor}

\newcommand{\ket}[1]{\left|#1\right\rangle}

\newcommand{\bra}[1]{\left\langle#1\right|}

\newcommand{\braket}[2]{\left\langle#1\middle|#2\right\rangle}

\begin{document}

\title{Coupled-channel structure and electromagnetic transitions in $X(3872)$: molecular--compact mixing in a model-space framework}
\author{M.~Monemzadeh\thanks{Corresponding author: \texttt{monem@kashanu.ac.ir}} \and N.~Tazimi\\[2pt]
Department of Physics, University of Kashan, Kashan, Iran\\
\texttt{tazimi@kashanu.ac.ir}}
\date{}
\maketitle

\begin{abstract}
We study the near-threshold structure of $X(3872)$ using two complementary descriptions of molecular--compact mixing. A model-space Hamiltonian is used to analyze spin recoupling and electromagnetic transition matrix elements, while a regulated coupled-channel calculation describes a bare compact configuration coupled to the neutral and charged $D\bar D^*$ continua. At the reference point $B=0.07$ MeV and $\Lambda=600$ MeV, the dynamical calculation gives $Z=10.14\%$, $P_1=85.43\%$, and $P_2=4.43\%$, indicating a dominant neutral molecular component. The cutoff scan quantifies the sensitivity of the bare-state fraction to the short-distance regulator. The electromagnetic analysis separates a model-space transition to a hypothetical $C$-odd $1^{+-}$ configuration from the constituent decay $D^{*0}\to D^0\gamma$. Calibrating the latter to the measured constituent radiative width gives a leading spectator estimate of $16.7$ keV for $X\to D^0\bar D^0\gamma$. We compare the coupled-channel composition with the effective-range analysis of BESIII and discuss the pionic $D^0\bar D^0\pi^0$ channel at leading spectator order, distinguishing this constituent contribution from the inclusive three-body line shape. The results provide a common model-space language for the dominant neutral-channel structure and its electromagnetic consequences.
\end{abstract}


\section{Introduction}

	The state $X(3872)$, now denoted $\chi_{c1}(3872)$, was discovered by the Belle Collaboration in 2003 and remains one of the best studied candidates for an exotic hadron~\cite{Belle2003}. Its mass lies extremely close to the neutral $D^0\bar D^{*0}$ threshold, which naturally motivates a shallow molecular interpretation, while compact tetraquark and mixed descriptions have also been developed~\cite{Swanson2004,Voloshin2004,Olsen2015,Guo2018,Esposito2025}. Recent analyses using coupled-channel dynamics emphasize the near-threshold molecular component~\cite{Kinugawa2024,Xu2025,Ji2026,Brambilla2025}, whereas compact and mixed descriptions have been invoked to account for short-distance radiative observables~\cite{Guo2015,Grinstein2024,Yu2024,Germani2025,Carducci2026}.

	Radiative observables provide a useful connection between the long-distance structure of the state and short-distance electromagnetic transitions. The LHCb Collaboration measured
	
	\begin{equation}
		\frac{\Gamma[X\to\psi(2S)\gamma]}{\Gamma[X\to J/\psi\gamma]}
		=1.67\pm0.21\pm0.12\pm0.04,
		\label{eq:LHCbratio}
	\end{equation}
	
	which places a nontrivial constraint on structural descriptions~\cite{LHCb2024}. Magnetic transition matrix elements can provide complementary information on spin recoupling~\cite{Lei2024,Soto2020}. In the present construction, however, the relevant matrix element connects the $C$-even $X(3872)$ configuration to a hypothetical $C$-odd $1^{+-}$ configuration. It is not the static magnetic moment of $X(3872)$, which vanishes by charge-conjugation symmetry, and it should not be identified with a measured radiative width unless a physical final state and its overlap with the model-space state are independently established.

	The present work reformulates an earlier constituent-quark construction. In that construction, a $\bar{\mathbf 3}\otimes\mathbf 3$ color configuration was used as a proxy for the molecular state and an off-diagonal magnetic moment was assigned to orthogonal color configurations. This is not physically appropriate: a neutral $D^0\bar D^{*0}$ molecule is a meson--meson color-singlet configuration with an extended relative wave function, whereas a diquark--antidiquark state describes a different short-distance organization. In the color notation used below, $\bar{\mathbf 3}$ labels the attractive antitriplet color representation of the $cu$ diquark, while $\mathbf 3$ labels that of the $\bar c\bar u$ antidiquark; their product is coupled to a color singlet. Moreover, the electromagnetic operator is color blind. A magnetic matrix element therefore cannot arise solely from the overlap of orthogonal color wave functions.

	We instead formulate the problem directly in a molecular--compact basis. The molecular component is represented by the spin part of the neutral $D^0\bar D^{*0}$ channel, while the compact component is represented by a diquark--antidiquark spin recoupling~\cite{Maiani2005}. The two components are mixed by a minimal effective Hamiltonian. A short-range three-body interaction is represented only through a shift of the compact diagonal energy. This is motivated by the calculation of Noh et al., who find more than $10$ MeV of additional repulsion for compact exotic configurations~\cite{Noh2025}; their result is not identified one-to-one with the phenomenological parameter used here.

	The paper has two parts. In the first, a minimal model space isolates how a short-range diagonal interaction changes the molecular--compact admixture and a spin-sensitive transition diagnostic. In the second, the same ingredients are realized dynamically: a coupled Schr\"odinger equation with a bare compact state, the two nearby $D\bar D^*$ thresholds and the measured $D^*$ widths yields the wave function of $X(3872)$, the compact probability as a prediction rather than an input, and a radiative decay, $X\to D^0\bar D^0\gamma$, whose dependence on the $D^*$ magnetic transition moment is explicit and is calibrated against measured $D^*\to D\gamma$ widths. The nonrelativistic constituent-quark treatment, the power counting and the remaining limitations are kept explicit throughout.

	\section{Model-space description}
	
	\label{sec:model}

	\subsection{Physical basis}

	We work with the neutral quark content $c\bar u\bar c u$. The Particle Data Group assigns $X(3872)$ the quantum numbers $I^G(J^{PC})=0^+(1^{++})$~\cite{PDG2024}. These quantum numbers motivate the $C$-even molecular and compact spin combinations introduced below. The molecular component is represented by the $C$-even spin combination
	
	\begin{equation}
		\ket{M_+}=
		\frac{1}{\sqrt2}\left[
		\ket{(c\bar u)_0(\bar c u)_1;J=1}+
		\ket{(c\bar u)_1(\bar c u)_0;J=1}
		\right].
		\label{eq:Mplus}
	\end{equation}
	
	This notation specifies only the spin part of the neutral $D^0\bar D^{*0}$ channel. A realistic molecular state also contains an extended relative wave function, charged $D^\pm D^{*\mp}$ channels, and long-range interactions, none of which is represented in Eq.~(\ref{eq:Mplus}).

	For the compact component we use
	
	\begin{equation}
		\ket{C_+}=
		\frac{1}{\sqrt2}\left[
		\ket{(cu)_1(\bar c\bar u)_0;J=1}+
		\ket{(cu)_0(\bar c\bar u)_1;J=1}
		\right],
		\label{eq:Cplus}
	\end{equation}
	
	with the color-singlet compact state understood as the properly coupled diquark--antidiquark configuration, $\bar{\mathbf 3}_{cu}\otimes\mathbf 3_{\bar c\bar u}\to\mathbf 1$. The antidiquark spin is coupled in the order $(\bar c\bar u)$ so that charge conjugation, which exchanges $c\leftrightarrow\bar c$ and $u\leftrightarrow\bar u$, maps $(cu)_S(\bar c\bar u)_{S'}$ into $(cu)_{S'}(\bar c\bar u)_{S}$ in spin space; with this ordering $\ket{C_+}$ is $C$-even like $\ket{M_+}$, the color--space factor being assumed to carry no additional sign. The distinction between the two components is therefore one of spatial and spin organization, together with their different color coupling, rather than an assumption that the electromagnetic operator directly measures color.

	The physical state is written as
	
	\begin{equation}
		\ket{X}=\cos\theta\,\ket{M_+}+\sin\theta\,\ket{C_+},
		\label{eq:Xmix}
	\end{equation}
	
	with
	
	\begin{equation}
		P_M=\cos^2\theta,\qquad P_C=\sin^2\theta,
		\qquad P_M+P_C=1.
		\label{eq:prob}
	\end{equation}
	
	Here $P_C$ is a probability in the chosen two-state model space and is not a model-independent field-theoretic compositeness.

	\subsection{Effective Hamiltonian and short-range shift}

	We use the minimal two-channel Hamiltonian
	
	\begin{equation}
		H=\begin{pmatrix}
			E_M & V_{MC}\\
			V_{MC} & E_C+\Delta_3
		\end{pmatrix}.
		\label{eq:H}
	\end{equation}
	
	The Hamiltonian in Eq.~(\ref{eq:H}) should be understood as a phenomenological projection of an effective coupled-channel problem onto the two-dimensional model space spanned by $|M_+\rangle$ and $|C_+\rangle$. In microscopic coupled-channel calculations, the diagonal entries generally contain threshold effects and energy-dependent self-energies, while the off-diagonal entry is generated by a transition kernel between compact and meson--meson sectors~\cite{Ortega2010,Guo2015}. We replace that energy-dependent problem by an energy-independent matrix evaluated near the $X(3872)$ pole. This reduction is made to isolate the effect of a short-range energy shift; it is not intended to replace a coupled Schr\"odinger or Lippmann--Schwinger calculation.

	Here $E_M$ and $E_C$ are reference energies for the molecular and compact configurations, $V_{MC}$ is the mixing matrix element, and $\Delta_3>0$ is a phenomenological short-range repulsive shift assigned to the compact channel. The basis states are model-space configurations rather than asymptotic eigenstates. Consequently, $P_C$ is a probability in this truncated basis and is not a model-independent field-theoretic compositeness. No controlled effective-field-theory power counting is claimed for the omitted relativistic, spin-dependent, spatial, and charged-channel contributions (see Sec.~\ref{sec:discussion}); the matrix provides an organizing phenomenological map rather than a precision prediction.

	For the lower eigenstate, we define $\theta\geq0$ through
	
	\begin{equation}
		\tan(2\theta)=\frac{2|V_{MC}|}{E_C+\Delta_3-E_M},
		\qquad 0\leq\theta<\frac{\pi}{4},
		\label{eq:theta}
	\end{equation}
	
	for the parameter range considered. The eigenvalues are
	
	\begin{equation}
		E_{\pm}=\frac{E_M+E_C+\Delta_3}{2}
		\pm\sqrt{\left(\frac{E_C+\Delta_3-E_M}{2}\right)^2+V_{MC}^2}.
		\label{eq:eigenvalues}
	\end{equation}

	The upper eigenvalue $E_+$ is not identified with an experimentally established resonance. It is the orthogonal partner generated by the truncated two-channel Hamiltonian and is reported only to display the spectrum of the model space. A physical interpretation of this level would require additional channels, a dynamical interaction kernel, and a pole analysis.

	\paragraph{Parameters.}
	
	We first consider the uncalibrated reference choice
	
	\begin{equation}
		E_M=3.872~\mathrm{GeV},\qquad
		E_C=3.894~\mathrm{GeV},\qquad
		V_{MC}=-0.012~\mathrm{GeV}.
		\label{eq:parameters}
	\end{equation}
	
	These are illustrative benchmark inputs and not the result of a fit; none is claimed to be fixed by QCD or by an independent spectral analysis. $E_M$ is placed at the physical $X(3872)$ mass, close to the neutral $D^0\bar D^{*0}$ threshold, to represent the near-threshold molecular reference configuration. The 22 MeV offset assigned to $E_C$ is a convenient benchmark separation between the two basis levels, not a predicted compact--molecular mass splitting; no independent measurement fixes this bare compact energy. Likewise, $|V_{MC}|=12$ MeV is a representative mixing scale chosen to illustrate a compact admixture of order ten percent, not a fitted or uniquely preferred value. The sign of $V_{MC}$ is a basis convention, while its magnitude controls the mixing. We therefore vary $E_C$ and $|V_{MC}|$ explicitly and interpret the resulting spread as parameter sensitivity, not as a statistical uncertainty. A posteriori, the coupled-channel realization of Sec.~\ref{sec:dynamics} yields effective mixing elements $V_{MC}^{\rm eff}=-10.8$ to $-15.9$~MeV for $\Lambda=400$--$800$~MeV, so the $12$~MeV benchmark is of a natural size; this is a consistency check, not a first-principles determination.

	With these inputs the lower eigenvalue does not coincide with the observed mass ($E_-=3.8687$ GeV at $\Delta_3=18$ MeV). As a consistency check we therefore also define a mass-calibrated benchmark. At the reference point $\Delta_3=18$ MeV we impose $E_-=M_X=3.872$ GeV. Solving the characteristic equation for the molecular reference energy gives
	
	\begin{equation}
		E_M^{\rm cal}=M_X+\frac{V_{MC}^2}{E_C+\Delta_3-M_X}
		=3.8756~\mathrm{GeV}.
		\label{eq:masscalibration}
	\end{equation}
	
	Here $E_M^{\rm cal}$ is a bare channel energy in the truncated Hamiltonian; it lies above the neutral threshold because the mixing pushes the lower eigenvalue down, and it should not be read as a physical molecular mass. The calibrated result is quoted separately from the uncalibrated scan so that the dependence on parameter fixing remains visible.

	\paragraph{Short-range shift.}
	
	The three-body contribution is introduced through
	
	\begin{equation}
		E_C\longrightarrow E_C+\Delta_3,
		\label{eq:shift}
	\end{equation}
	
	and we scan
	
	\begin{equation}
		\Delta_3=0,\ 10,\ 15,\ 18,\ 20,\ 25~\mathrm{MeV}.
		\label{eq:scan}
	\end{equation}
	
	The interval $10$--$25$ MeV is used as a sensitivity range motivated by the sign and the order of magnitude ($>10$ MeV) of the short-range repulsion found in Ref.~\cite{Noh2025}; $\Delta_3$ itself is not fitted to that calculation, and $\Delta_3=0$ is shown as a reference without the shift. We retain this term because the purpose of the present benchmark is to isolate how a short-range diagonal interaction changes the two-channel admixture. We do not claim that this effect is parametrically larger than relativistic or spin-dependent corrections; the relation between these effects is discussed in Sec.~\ref{sec:discussion}. Only the sum $E_C+\Delta_3$ enters the Hamiltonian, so $E_C$ and $\Delta_3$ are degenerate: shifting $E_C$ by $-10$~MeV is equivalent to lowering $\Delta_3$ by $10$~MeV. They are kept separate only to track the assumed origin of the shift (see Sec.~\ref{sec:dynamics}).

	\section{Electromagnetic transition diagnostic}
	
	\label{sec:em}

	At leading order in the nonrelativistic constituent-quark picture~\cite{DeRujula1975,Maiani2005}, the spin magnetic-moment operator is
	
	\begin{equation}
		\hat\mu_z=\sum_i\frac{e_i}{2m_i}\sigma_{z,i},
		\label{eq:muoperator}
	\end{equation}
	
	where $e_i$ includes the sign of the quark or antiquark charge. In nuclear magnetons,
	
	\begin{equation}
		\mu_i=Q_i\frac{m_p}{m_i}\,\mu_N,
		\qquad
		\mu_N=\frac{e}{2m_p}.
		\label{eq:mui}
	\end{equation}
	
	For the illustrative numerical evaluation we use the following quark-mass inputs for the one-body operator:
	
	\begin{equation}
		m_u=m_d=0.336~\mathrm{GeV},\qquad
		m_c=1.275~\mathrm{GeV},\qquad
		m_p=0.938272~\mathrm{GeV}.
		\label{eq:masses}
	\end{equation}
	
	$m_u$ is a typical constituent-quark-model value motivated by light-baryon magnetic moments~\cite{DeRujula1975}, whereas $m_c=1.275$ GeV is the PDG charm-quark mass input~\cite{PDG2024}; these choices do not constitute a single, consistently fitted constituent-mass scheme. They are model inputs rather than parameters determined by the present calculation, and the effect of using a heavier charm-mass input, $m_c=1.5$ GeV, is given in Sec.~\ref{sec:results}. They give
	
	\begin{align}
		\mu_u&=+1.8617\mu_N,&
		\mu_{\bar u}&=-1.8617\mu_N,\nonumber\\
		\mu_c&=+0.4906\mu_N,&
		\mu_{\bar c}&=-0.4906\mu_N.
		\label{eq:quarkmus}
	\end{align}

	The operator in Eq.~(\ref{eq:muoperator}) is color blind. Thus, for orthogonal color states with identical spin-space factors,
	
	\begin{equation}
		\bra{C_1}\hat\mu_z\ket{C_2}=0
		\qquad\text{if}\qquad
		\braket{C_1}{C_2}=0.
		\label{eq:colorzero}
	\end{equation}
	
	The electromagnetic sensitivity in the present model therefore comes from the different spin--flavor recouplings and their mixing, not from a color-off-diagonal magnetic moment.

	\paragraph{Why a transition moment.}
	
	The operator $\hat\mu_z$ is odd under charge conjugation, whereas $\ket{X}$ is $C$-even. The static magnetic moment of $X(3872)$ therefore vanishes identically in this (and any) $C$-symmetric description; explicitly,
	
	\begin{equation}
		\bra{M_+}\hat\mu_z\ket{M_+}=0,
		\qquad
		\bra{C_+}\hat\mu_z\ket{C_+}=0.
		\label{eq:staticzero}
	\end{equation}
	
	The nonvanishing quantity is the transition moment to the corresponding $C$-odd spin recouplings,
	
	\begin{align}
		\ket{M_-}&=\frac{1}{\sqrt2}\left[
		\ket{(c\bar u)_0(\bar c u)_1}-
		\ket{(c\bar u)_1(\bar c u)_0}\right],\nonumber\\
		\ket{C_-}&=\frac{1}{\sqrt2}\left[
		\ket{(cu)_1(\bar c\bar u)_0}-
		\ket{(cu)_0(\bar c\bar u)_1}\right].
		\label{eq:minusstates}
	\end{align}
	
	These states ($C=-$, $P=+$, $J=1$, i.e.\ $1^{+-}$-like) define a spin-space diagnostic and are not identified with an experimentally established resonance.

	\paragraph{Spin matrix elements.}
	
	Consider $J=1$, $M=1$ states in which one pair has spin $0$ and the other spin $1$ with $m=1$. The spin-$0$ pair does not contribute to $\langle\hat\mu_z\rangle$, and the spin-$1$, $m=1$ pair contributes the sum of its two constituent moments; a one-body operator cannot change the spin of both pairs at once. For the molecular configurations
	
	$A=(c\bar u)_0(\bar c u)_1$ and $B=(c\bar u)_1(\bar c u)_0$ this gives $\langle A|\hat\mu_z|A\rangle=\mu_{\bar c}+\mu_u=\mu_u-\mu_c$, $\langle B|\hat\mu_z|B\rangle=\mu_c+\mu_{\bar u}=-(\mu_u-\mu_c)$ and $\langle A|\hat\mu_z|B\rangle=0$. Hence
	
	\begin{equation}
		\mu_M\equiv\bra{M_-}\hat\mu_z\ket{M_+}
		=\tfrac12\left(\langle A|\hat\mu_z|A\rangle-\langle B|\hat\mu_z|B\rangle\right)
		=\mu_u-\mu_c=+1.3711\,\mu_N.
		\label{eq:muM}
	\end{equation}
	
	For the compact configurations $A'=(cu)_1(\bar c\bar u)_0$ and $B'=(cu)_0(\bar c\bar u)_1$ one finds $\langle A'|\hat\mu_z|A'\rangle=\mu_c+\mu_u$ and $\langle B'|\hat\mu_z|B'\rangle=-(\mu_c+\mu_u)$, so that
	
	\begin{equation}
		\mu_C\equiv\bra{C_-}\hat\mu_z\ket{C_+}
		=\mu_u+\mu_c=+2.3523\,\mu_N.
		\label{eq:muC}
	\end{equation}
	
	The relative sign of $\mu_M$ and $\mu_C$ refers to the phase conventions of Eqs.~(\ref{eq:Mplus}), (\ref{eq:Cplus}) and (\ref{eq:minusstates}); it matters only together with the sign of the $C$-odd mixing angle $\phi$ defined below, which is why $\phi$ is varied over both signs in Sec.~\ref{sec:results}. These spin matrix elements were also verified by direct evaluation in the full $16$-dimensional spin space of the four constituents.

	\paragraph{Cross-channel matrix elements.}
	
	Let the $C$-odd diagnostic state be
	
	\begin{equation}
		\ket{Y}=\cos\phi\,\ket{M_-}+\sin\phi\,\ket{C_-}.
		\label{eq:Y}
	\end{equation}
	
	The most general transition matrix element within this model space is
	
	\begin{align}
		\mu_{X\to Y}={}&
		\cos\phi\cos\theta\,\mu_M+
		\sin\phi\sin\theta\,\mu_C
		\nonumber\\
		&+\cos\phi\sin\theta\,\mu_{MC}^{(-+)}+
		\sin\phi\cos\theta\,\mu_{CM}^{(-+)},
		\label{eq:generaltransitionfull}
	\end{align}
	
	where
	
	\begin{equation}
		\mu_{MC}^{(-+)}\equiv\bra{M_-}\hat\mu_z\ket{C_+},
		\qquad
		\mu_{CM}^{(-+)}\equiv\bra{C_-}\hat\mu_z\ket{M_+}.
		\label{eq:crossmatrixelements}
	\end{equation}
	
	Evaluating the spin part explicitly, we find that $\ket{M_+}$ and $\ket{C_+}$ coincide as spin vectors (they differ only in their color and spatial organization), so that the spin parts of the cross elements are $\mu_M$ and $\mu_C$ themselves, respectively. The full cross elements are therefore these spin values multiplied by the overlap of the color--space parts of the two channels. We parametrize this overlap by a single effective factor $\varepsilon$,
	
	\begin{equation}
		\mu_{MC}^{(-+)}=\varepsilon\,\mu_M,
		\qquad
		\mu_{CM}^{(-+)}=\varepsilon\,\mu_C .
		\label{eq:crosseps}
	\end{equation}
	
	The color recoupling coefficient between the meson--meson singlet and the $\bar{\mathbf3}\otimes\mathbf3$ diquark--antidiquark singlet is $1/\sqrt3$ in magnitude, following the standard color recoupling of meson--meson and diquark--antidiquark bases~\cite{Maiani2005,Ortega2010}. The spatial overlap of an extended molecular wave function with a compact core is an additional dynamical quantity and is not calculated here. The factorized approximation used as a baseline consists of setting $\varepsilon=0$; this is a simplifying overlap assumption, not a first-principles result. It is not a consequence of color blindness: the fact that the operator does not itself change color does not prove that spatially resolved cross-channel matrix elements vanish. We therefore report the dependence on $\varepsilon$ explicitly in Sec.~\ref{sec:results}. With $\varepsilon=0$,
	
	\begin{equation}
		\mu_{X\to Y}=\cos\theta\cos\phi\,\mu_M+
		\sin\theta\sin\phi\,\mu_C,
		\label{eq:generaltransition}
	\end{equation}
	
	and for the illustrative common-angle closure $\phi=\theta$,
	
	\begin{equation}
		\mu_{X\to Y}=\cos^2\theta\,\mu_M+\sin^2\theta\,\mu_C
		=\left(1.3711+0.9812\sin^2\theta\right)\mu_N.
		\label{eq:mixtransition}
	\end{equation}
	
	The equality $\phi=\theta$ is a closure assumption rather than a dynamical consequence of the electromagnetic operator: the $C$-odd sector has its own Hamiltonian, whose mixing angle (and sign) this model does not determine. We therefore treat Eq.~(\ref{eq:mixtransition}) as a benchmark relation and quantify the separate $\phi$ dependence below. In particular, a measured value of this matrix element would not by itself determine $P_C$: different choices of $E_M$, $E_C$, $V_{MC}$, $\phi$, and $\varepsilon$ can lead to different state compositions and transition moments. An extraction of the compact fraction would require independent constraints on the $C$-odd sector and on the overlap parameters, together with a common dynamical treatment of both charge-conjugation sectors.

	\section{Model-space results}
	
	\label{sec:results}

	Using Eqs.~(\ref{eq:theta}) and (\ref{eq:mixtransition}), the parameter scan is summarized in Table~\ref{tab:results}. Within the stated benchmark closure ($\phi=\theta$, $\varepsilon=0$), increasing the short-range repulsive shift raises the compact-channel energy, suppresses the compact probability by a factor of about three over the scanned range, and moves the model-space matrix element toward the molecular limit $\mu_M$. This trend is conditional on the chosen two-state basis and does not establish a one-to-one observable determination of the compact fraction.

	\begin{table}[ht]
		
		\centering
		
		\caption{Results for the uncalibrated reference Hamiltonian ($\varepsilon=0$, $\phi=\theta$). The last column is an electromagnetic transition diagnostic and is not a prediction for an experimentally measured radiative width.}
		
		\label{tab:results}
		
		\begin{tabular}{cccc}
			\toprule
			$\Delta_3$ (MeV) & $\theta$ (deg) & $P_C$ (\%) & $\mu_{X\to Y}$ ($\mu_N$)\\
			\midrule
			0  & 23.745 & 16.214 & 1.5301\\
			10 & 18.435 & 10.000 & 1.4692\\
			15 & 16.485 & 8.052  & 1.4501\\
			18 & 15.482 & 7.125  & 1.4410\\
			20 & 14.872 & 6.588  & 1.4357\\
			25 & 13.525 & 5.470  & 1.4247\\
			\bottomrule
		\end{tabular}
		
	\end{table}

	For comparison, the mass-calibrated benchmark defined by Eq.~(\ref{eq:masscalibration}) gives Table~\ref{tab:calibrated}.
	
	\begin{table}[ht]
		
		\centering
		
		\caption{Mass-calibrated benchmark with $E_M^{\rm cal}=3.8756$ GeV ($\varepsilon=0$, $\phi=\theta$). The lower eigenvalue equals $3.872$ GeV at the reference point $\Delta_3=18$ MeV.}
		
		\label{tab:calibrated}
		
		\begin{tabular}{ccccc}
			\toprule
			$\Delta_3$ (MeV) & $\theta$ (deg) & $P_C$ (\%) & $\mu_{X\to Y}$ ($\mu_N$) & $E_-$ (GeV)\\
			\midrule
			0  & 26.262 & 19.578 & 1.5632 & 3.86968\\
			10 & 20.100 & 11.810 & 1.4869 & 3.87121\\
			15 & 17.850 & 9.396  & 1.4632 & 3.87174\\
			18 & 16.699 & 8.257  & 1.4521 & 3.87200\\
			20 & 16.003 & 7.600  & 1.4456 & 3.87216\\
			25 & 14.471 & 6.245  & 1.4323 & 3.87250\\
			\bottomrule
		\end{tabular}
		
	\end{table}

	At the representative value $\Delta_3=18$ MeV, the uncalibrated reference calculation gives
	
	\begin{equation}
		\theta=15.48^\circ,\qquad P_C=7.13\%,\qquad \mu_{X\to Y}=1.441\mu_N,
		\label{eq:central}
	\end{equation}
	
	and the mass-calibrated benchmark gives $\theta=16.70^\circ$, $P_C=8.26\%$ and $\mu_{X\to Y}=1.452\mu_N$. The difference is a parameter-fixing sensitivity, not a statistical error estimate.

	\paragraph{Sensitivity to the $C$-odd mixing angle.}
	
	Table~\ref{tab:phisensitivity} shows the dependence on the independent angle $\phi$ at the calibrated reference point. This variation is not assigned as a statistical uncertainty; it measures the structural dependence on the closure assumption, and it includes negative $\phi$ because the sign of the $C$-odd mixing is convention dependent (Sec.~\ref{sec:em}).
	
	\begin{table}[ht]
		
		\centering
		
		\caption{Sensitivity of the transition diagnostic to the independent $C$-odd mixing angle at $\Delta_3=18$ MeV in the mass-calibrated benchmark ($\varepsilon=0$).}
		
		\label{tab:phisensitivity}
		
		\begin{tabular}{ccc}
			\toprule
			$\phi/\theta$ & $\phi$ (deg) & $\mu_{X\to Y}$ ($\mu_N$)\\
			\midrule
			$-1.0$ & $-16.699$ & 1.0636\\
			$-0.5$ & $-8.350$  & 1.2012\\
			0.0 & 0.000 & 1.3132\\
			0.5 & 8.350 & 1.3975\\
			1.0 & 16.699 & 1.4521\\
			1.5 & 25.049 & 1.4759\\
			2.0 & 33.398 & 1.4684\\
			\bottomrule
		\end{tabular}
		
	\end{table}

	\paragraph{Sensitivity to the cross-channel overlap.}
	
	Table~\ref{tab:eps} shows the effect of a nonzero $\varepsilon$ in Eq.~(\ref{eq:crosseps}) at the calibrated reference point with $\phi=\theta$. The value $|\varepsilon|=1/\sqrt3$ corresponds to the color recoupling coefficient alone with unit spatial overlap and is shown only as an extreme reference.
	
	\begin{table}[ht]
		
		\centering
		
		\caption{Dependence of $\mu_{X\to Y}$ on the effective cross-channel overlap $\varepsilon$ at $\Delta_3=18$ MeV (mass-calibrated benchmark, $\phi=\theta$).}
		
		\label{tab:eps}
		
		\begin{tabular}{cc}
			\toprule
			$\varepsilon$ & $\mu_{X\to Y}$ ($\mu_N$)\\
			\midrule
			$-0.3$ & 1.1446\\
			$-0.1$ & 1.3496\\
			0 & 1.4521\\
			$+0.1$ & 1.5545\\
			$+0.3$ & 1.7595\\
			\bottomrule
		\end{tabular}
		
	\end{table}

	\paragraph{Sensitivity to the Hamiltonian and quark-model inputs.}
	
	In the uncalibrated scan at $\Delta_3=18$ MeV, varying $|V_{MC}|$ by $\pm20\%$ changes $P_C$ from $4.92\%$ to $9.42\%$ and $\mu_{X\to Y}$ from $1.419\mu_N$ to $1.464\mu_N$; shifting $E_C$ by $\mp10$ MeV changes $P_C$ from $10.96\%$ to $4.92\%$ and $\mu_{X\to Y}$ from $1.479\mu_N$ to $1.419\mu_N$. Replacing $m_c=1.275$ GeV by $1.5$ GeV changes the channel moments to $\mu_M=1.445\mu_N$ and $\mu_C=2.279\mu_N$.

	Taken together, the results show that within this model space $\mu_{X\to Y}$ is only weakly sensitive to the short-range shift (about $7\%$ over $\Delta_3=0$--$25$ MeV) and to $|V_{MC}|$ and $E_C$ (a few percent), but depends more strongly on the unconstrained $C$-odd mixing angle and on the cross-channel overlap. The diagnostic is thus useful as a map of which assumptions matter, not as a sharp discriminator of $P_C$ by itself.

	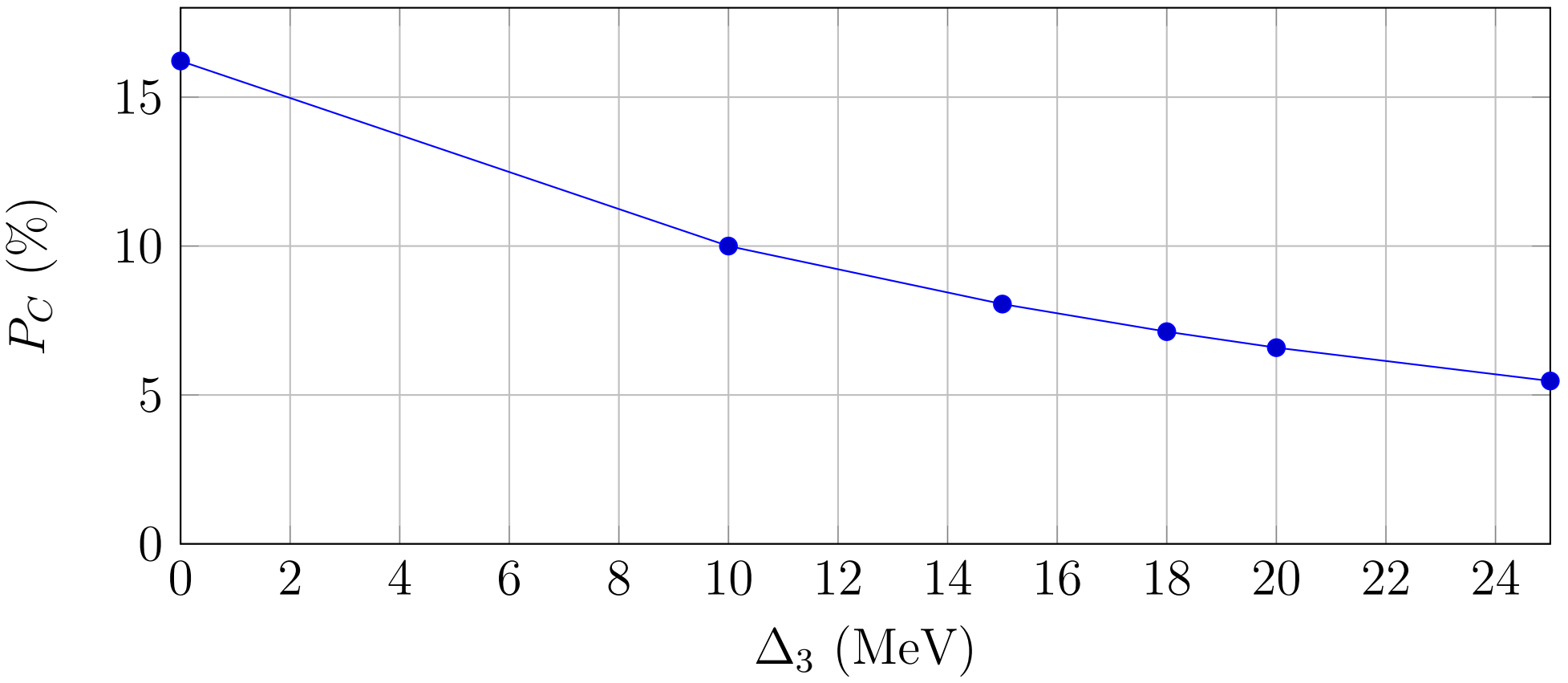
\begin{figure}[ht]
		
		\centering
		
		\begin{tikzpicture}
			\begin{axis}[
				width=0.78\linewidth,height=6.0cm,
				xlabel={$\Delta_3$ (MeV)},ylabel={$P_C$ (\%)},xmin=0,xmax=25,ymin=0,ymax=18,grid=major,mark size=2pt]
				\addplot+[mark=*] coordinates {(0,16.2138) (10,10.0000) (15,8.05194) (18,7.12535) (20,6.58784) (25,5.46974)};
			\end{axis}
		\end{tikzpicture}
		
		\caption{Compact probability as a function of the phenomenological short-range shift for the uncalibrated reference Hamiltonian.}
		
		\label{fig:PC}
		
	\end{figure}

	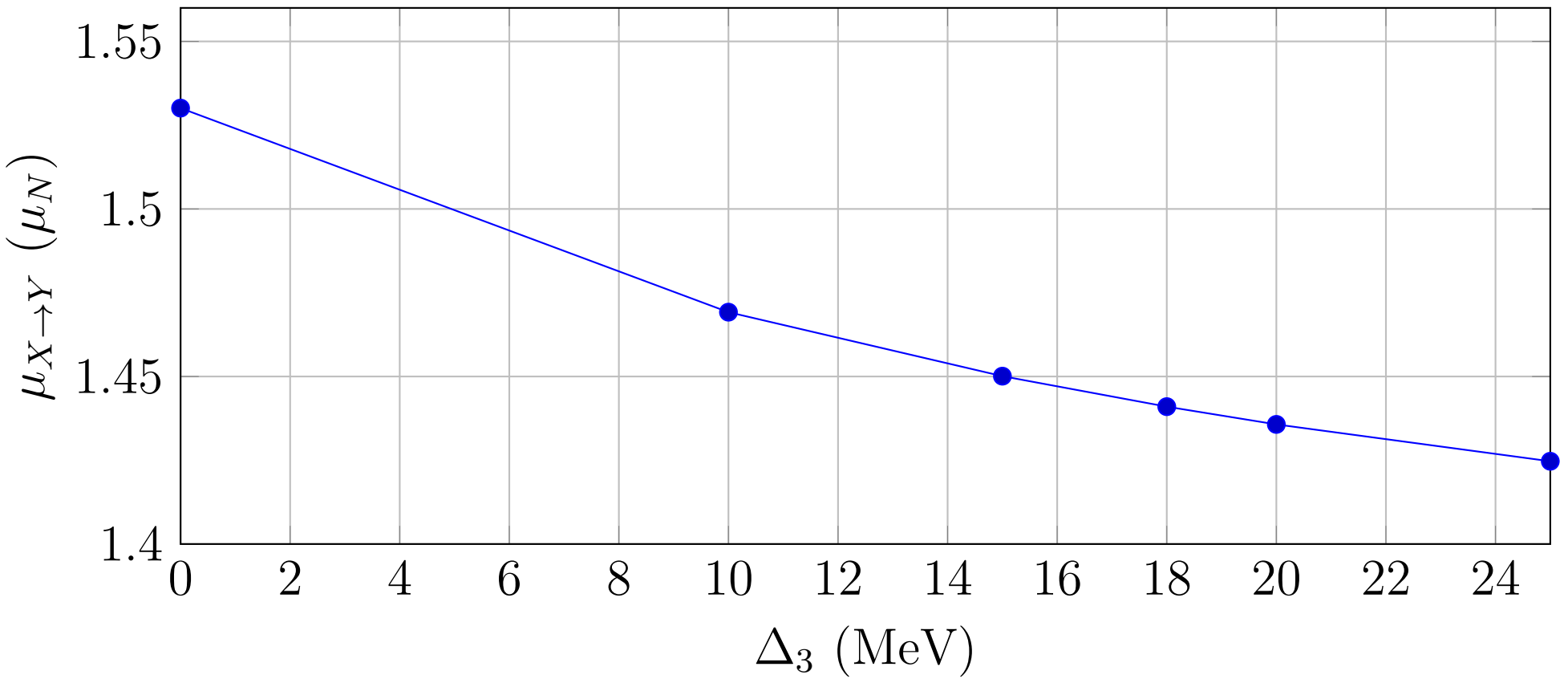
\begin{figure}[ht]
		
		\centering
		
		\begin{tikzpicture}
			\begin{axis}[
				width=0.78\linewidth,height=6.0cm,
				xlabel={$\Delta_3$ (MeV)},ylabel={$\mu_{X\to Y}$ ($\mu_N$)},xmin=0,xmax=25,ymin=1.40,ymax=1.56,grid=major,mark size=2pt]
				\addplot+[mark=*] coordinates {(0,1.5301) (10,1.4692) (15,1.4501) (18,1.4410) (20,1.4357) (25,1.4247)};
			\end{axis}
		\end{tikzpicture}
		
		\caption{Electromagnetic transition diagnostic ($\varepsilon=0$, $\phi=\theta$) as a function of the same short-range shift for the uncalibrated reference Hamiltonian. The trend follows from the suppression of the compact component in Eq.~(\ref{eq:mixtransition}).}
		
		\label{fig:mu}
		
	\end{figure}

	In the two limiting spin-recoupling cases, Eq.~(\ref{eq:mixtransition}) gives
	
	\begin{equation}
		\mu_{X\to Y}^{(M)}=1.3711\mu_N,
		\qquad
		\mu_{X\to Y}^{(C)}=2.3523\mu_N.
		\label{eq:limits}
	\end{equation}
	
	The reference calculation interpolates between these limits. No experimentally established state is assigned to $Y$, so no absolute radiative width is quoted.

	\section{Dynamical realization: coupled Schr\"odinger equation}
	
	\label{sec:dynamics}

	\subsection{Equation of motion}

	The energy-independent two-state matrix of Sec.~\ref{sec:model} is now replaced by a coupled-channel Schr\"odinger (Lippmann--Schwinger) problem in the $S$-wave $J^{PC}=1^{++}$ sector. The compact configuration is a bare state $|c\rangle$ of energy $\varepsilon_c=E_C+\Delta_3$, coupled to the isoscalar combination of the two nearby meson--meson channels: (1) $D^0\bar D^{*0}+{\rm c.c.}$ with threshold $T_1=3871.69$~MeV and (2) $D^+D^{*-}+{\rm c.c.}$ with $T_2=3879.92$~MeV ($\Delta_{\rm th}=8.23$~MeV). Such a bare-state-plus-continuum construction is the standard framework for the interplay of compact and molecular components in near-threshold states~\cite{Baru2010,Hanhart2011}. With the relative momentum $\bm p$ and reduced masses $\mu_i$,
	
	\begin{align}
		H&=\sum_{i=1,2}\int\!\frac{d^3p}{(2\pi)^3}\left(T_i-\tfrac{i}{2}\Gamma_i+\frac{p^2}{2\mu_i}\right)\nonumber\\
		&\quad\times|\bm p,i\rangle\langle\bm p,i|+\varepsilon_c\,|c\rangle\langle c|\nonumber\\
		&\quad+\sum_{i=1,2}g_i\int\!\frac{d^3p}{(2\pi)^3}\,f(p)\left(|\bm p,i\rangle\langle c|+{\rm h.c.}\right),\nonumber\\
		&\qquad f(p)=e^{-p^2/\Lambda^2},\qquad g_1=g_2=\frac{g}{\sqrt2},
		\label{eq:Hdyn}
	\end{align}
	
	where $\Gamma_1=\Gamma(D^{*0})$ and $\Gamma_2=\Gamma(D^{*\pm})$ are the measured $D^*$ widths (Sec.~\ref{sec:radiative}) and the equal couplings express that the compact state is an isoscalar. The eigenstate is
	
	\begin{equation}
		|X\rangle=\sqrt Z\,|c\rangle+\sum_i\int\!\frac{d^3p}{(2\pi)^3}\,\psi_i(p)\,|\bm p,i\rangle,
		\qquad
		\psi_i(p)=\frac{g_i\sqrt Z\,f(p)}{E-T_i+\tfrac{i}{2}\Gamma_i-p^2/2\mu_i},
		\label{eq:wavefunction}
	\end{equation}
	
	and the eigenvalue condition is
	
	\begin{equation}
		E-\varepsilon_c=\frac{g^2}{2}\left[G_1(E)+G_2(E)\right],
		\qquad
		G_i(E)=\int\!\frac{d^3p}{(2\pi)^3}\frac{f(p)^2}{E-T_i+\tfrac{i}{2}\Gamma_i-p^2/2\mu_i}.
		\label{eq:poledyn}
	\end{equation}
	
	The same pole condition follows from the dressed propagator of the bare compact state. Defining
	\begin{equation}
		D_0(E)=\frac{1}{E-\varepsilon_c},\qquad
		\Sigma(E)=\frac{g^2}{2}\left[G_1(E)+G_2(E)\right],
		\label{eq:selfenergy}
	\end{equation}
	the repeated transitions from the compact state into either continuum and back generate the Dyson series
	\begin{equation}
		D(E)=D_0+D_0\Sigma D_0+D_0\Sigma D_0\Sigma D_0+\cdots
		=\frac{D_0}{1-\Sigma D_0}
		=\frac{1}{E-\varepsilon_c-\Sigma(E)}.
		\label{eq:dyson}
	\end{equation}
	The pole is a zero of the inverse dressed propagator, $D^{-1}(E)=0$, which reproduces Eq.~(\ref{eq:poledyn}). Thus the self-energy resums compact--continuum mixing to all orders within the separable regulated interaction adopted here.
	
	The pole is complex when the finite $D^*$ widths are included. Residues and channel weights evaluated directly at that complex pole are generally complex and should not be interpreted as ordinary probabilities. We therefore define the channel-composition probabilities in the stable-constituent limit, $\Gamma_i=0$, at the real bound-state energy $E_0=T_1-B$. Let
	
	\begin{equation}
		G_i^{(0)}(E)=\int\frac{d^3p}{(2\pi)^3}\frac{f(p)^2}{E-T_i-p^2/(2\mu_i)},
		\qquad E_0-\varepsilon_c=\frac{g_0^2}{2}\sum_iG_i^{(0)}(E_0),
		\label{eq:stablepole}
	\end{equation}
	
	For each chosen $(\Lambda,\Delta_3,B)$, the real stable-channel pole condition fixes $g_0^2$ through $g_0^2=2(E_0-\varepsilon_c)/\sum_iG_i^{(0)}(E_0)$; the parameters are restricted to the branch for which this gives a positive coupling squared. The finite-width coupling $g$ is then fixed by imposing $\operatorname{Re}E=T_1-B$ in the complex pole equation, with the imaginary part of the pole determined self-consistently. The normalized compact and meson-channel probabilities are then
	
	\begin{equation}
		\begin{aligned}
			Z_0&=\left[1+\frac{g_0^2}{2}\sum_i\bigl(-G_i^{(0)\prime}(E_0)\bigr)\right]^{-1},\\
			P_i&=Z_0\,\frac{g_0^2}{2}\bigl(-G_i^{(0)\prime}(E_0)\bigr),\\
			Z_0+P_1+P_2&=1 .
		\end{aligned}
		\label{eq:ZP}
	\end{equation}
	
	These expressions follow directly from normalization of the stable-channel state. Substituting the stable-limit wave function into the norm gives
\begin{equation}
\begin{aligned}
P_i&=\int\!\frac{d^3p}{(2\pi)^3}|\psi_i(p)|^2
=Z_0g_i^2\left[-G_i^{(0)\prime}(E_0)\right],\\
-G_i^{(0)\prime}(E_0)&=\int\!\frac{d^3p}{(2\pi)^3}
\frac{f(p)^2}{\left(E_0-T_i-p^2/2\mu_i\right)^2}.
\end{aligned}
\label{eq:probderivation}
\end{equation}
The normalization $Z_0+P_1+P_2=1$ then gives Eq.~(\ref{eq:ZP}). This is the standard stable-constituent compositeness normalization for a regulated bound state~\cite{Weinberg1965,Baru2010,Hanhart2011}. Below, $Z$ denotes this stable-channel compact probability $Z_0$. At the reference point, the coupling squared fixed in the complex-threshold calculation differs from $g_0^2$ by less than $0.1\%$, and the pole width is $51.2$ keV.
	
	Projecting $|X\rangle$ onto the normalized molecular part reproduces the structure of Eq.~(\ref{eq:H}) with an effective mixing element
	
	\begin{equation}
		V_{MC}^{\rm eff}=(E-\varepsilon_c)\sqrt{\frac{Z}{1-Z}},
		\label{eq:Veff}
	\end{equation}
	
	and $P_C$ of the model space is identified with $Z$. In this realization the compact probability is not an input: for each $(\Lambda,\Delta_3,B)$, the coupling for the complex-pole calculation is fixed by requiring ${\rm Re}\,E=T_1-B$. The composition probability is then evaluated separately in the stable-constituent limit as defined above. The calculation was done with the script supplied with this paper.

	\subsection{Inputs}

	Masses are PDG values~\cite{PDG2024}: $m_{D^0}=1864.84$, $m_{D^{*0}}=2006.85$, $m_{D^\pm}=1869.66$, $m_{D^{*\pm}}=2010.26$~MeV, giving $\mu_1=966.6$ and $\mu_2=968.7$~MeV. We take a binding energy $B=T_1-M_X=0.07$~MeV as baseline and scan $B=0.01$--$0.2$~MeV, which covers the difference between the PDG mass and the neutral threshold within their uncertainties ($|M_X-T_1|\lesssim0.1$~MeV). The widths are $\Gamma(D^{*+})=83.3$~keV~\cite{BaBar2013} and $\Gamma(D^{*0})=55.6$~keV, obtained from the measured $D^{*+}$ width and branching fractions~\cite{PDG2024} by isospin symmetry and $p^3$ scaling of the $D\pi$ rate (Sec.~\ref{sec:radiative}). The reference energy $E_C=3894$~MeV and the shift $\Delta_3$ are those of Sec.~\ref{sec:model}. The Gaussian cutoff $\Lambda$ plays the role of the inverse range of the compact--meson transition; we use $\Lambda=600$~MeV as central value and scan $300$--$1000$~MeV (ranges $0.66$--$0.20$~fm), with $400$--$800$~MeV as the range we regard as natural. Its variation is used below as the principal estimate of regulator-dependent (higher-order) effects.

	\paragraph{Effective number of parameters.} In the dynamical realization the compact level enters only through $\varepsilon_c=E_C+\Delta_3$, the binding energy $B$ is taken from data, and the coupling $g$ is fixed by the pole condition. The independent model parameters are therefore $\varepsilon_c$ and $\Lambda$, while $Z$, $P_1$, $P_2$ and $V_{MC}^{\rm eff}$ are outputs. The $C$-odd mixing angle $\phi$ and the overlap parameter $\varepsilon$ enter only the model-space matrix element $\mu_{X\to Y}$ and do not affect $Z$, $P_1$, $P_2$ or the radiative widths.

	\subsection{Power counting and limitations}
	
	\label{subsec:pc}

	For $B=0.01$--$0.2$ MeV the neutral-channel binding momentum is $\gamma=\sqrt{2\mu_1B}=4.4$--$19.7$ MeV ($11.6$ MeV at $B=0.07$ MeV). The momentum scale associated with the charged threshold is $\kappa_2=\sqrt{2\mu_2(B+\Delta_{\rm th})}=126.4$--$127.8$ MeV, whereas $m_\pi\simeq135$--$140$ MeV. Thus $\gamma/m_\pi\simeq0.03$--$0.15$ characterizes the long-distance neutral component, but $\kappa_2/m_\pi\simeq0.90$--$0.95$ is not small. Since the charged channel is retained explicitly, this ratio does not by itself establish that a particular omitted correction is of order $90\%$; it does, however, prevent us from using $\gamma/m_\pi$ alone to assign a uniform $\mathcal{O}(10\%)$ uncertainty to all observables of the coupled-channel model.
	
	The regulator dependence is displayed by varying $\Lambda$ in Tables~\ref{tab:dyn_delta3} and~\ref{tab:dyn_lambda}. This variation measures sensitivity within the chosen regulated model; it is not a substitute for calculating omitted interactions. Pion exchange and its coupling of partial waves, including $S$--$D$ mixing, have been studied in coupled-channel treatments~\cite{Baru2016,Kalashnikova2013}; dynamical $D\bar D\pi$ effects and the associated three-body cut have also been analyzed explicitly~\cite{Baru2011,Hanhart2010}. These ingredients, as well as an energy-dependent short-range kernel, have not been included systematically in the present calculation, and their combined numerical effect is not assigned a universal percentage here. The estimate $\gamma^2/m_D^2\simeq4\times10^{-5}$ at the reference point applies only to relativistic kinematic corrections at the neutral long-distance binding scale. It is not an estimate of all relativistic corrections over the regulated momentum integrals. The uncertainty of the quark-level spin operator is treated separately through the comparison with measured $D^*\to D\gamma$ widths in Sec.~\ref{sec:radiative}.
	
	\subsection{Results}

	Table~\ref{tab:dyn_delta3} gives the compact probability for the three cutoffs together with the model-space $P_C$ of Table~\ref{tab:results}. The trend with $\Delta_3$ is the same, and for $\Lambda=400$--$600$~MeV the magnitude agrees with the model-space values within a few percentage points; the dependence on $\Lambda$ (equivalently, on the effective range) is the dominant uncertainty of $Z$.
	
	\begin{table}[ht]
		
		\centering
		
		\caption{Compact probability $Z$ (\%) of the coupled Schr\"odinger model at $B=0.07$~MeV for three cutoffs, compared with the model-space $P_C$ (uncalibrated reference) of Table~\ref{tab:results}.}
		
		\label{tab:dyn_delta3}
		
		\begin{tabular}{ccccc}
			\toprule
			$\Delta_3$ (MeV) & $Z$, $\Lambda{=}400$ & $Z$, $\Lambda{=}600$ & $Z$, $\Lambda{=}800$ & $P_C$ (model space)\\
			\midrule
			0  & 11.39 & 16.92 & 21.89 & 16.21\\
			10 &  8.16 & 12.34 & 16.23 & 10.00\\
			15 &  7.14 & 10.87 & 14.37 &  8.05\\
			18 &  6.65 & 10.14 & 13.44 &  7.13\\
			20 &  6.35 &  9.71 & 12.89 &  6.59\\
			25 &  5.72 &  8.77 & 11.69 &  5.47\\
			\bottomrule
		\end{tabular}
		
	\end{table}

	At the reference point ($\Lambda=600$~MeV, $\Delta_3=18$~MeV, $B=0.07$~MeV) the probabilities are $Z=10.1\%$, $P_{D^0\bar D^{*0}}=85.4\%$ and $P_{D^+D^{*-}}=4.4\%$, and the effective mixing element of Eq.~(\ref{eq:Veff}) is $V_{MC}^{\rm eff}=-13.6$~MeV (between $-10.8$ and $-15.9$~MeV for $\Lambda=400$--$800$~MeV), i.e.\ close to the benchmark $-12$~MeV of Eq.~(\ref{eq:parameters}). The molecular part has an r.m.s.\ relative distance of $12.1$~fm. Table~\ref{tab:dyn_lambda} shows the dependence on $\Lambda$ and $B$.
	
	\begin{table}[ht]
		
		\centering
		
		\caption{Dependence on the cutoff $\Lambda$ (at $B=0.07$~MeV) and on the binding energy $B$ (at $\Lambda=600$~MeV), both at $\Delta_3=18$~MeV. $r_{\rm rms}$ is the r.m.s.\ relative distance of the molecular component.}
		
		\label{tab:dyn_lambda}
		
		\begin{tabular}{ccccc}
			\toprule
			& $Z$ (\%) & $P_{D^0\bar D^{*0}}$ (\%) & $P_{D^+D^{*-}}$ (\%) & $r_{\rm rms}$ (fm)\\
			\midrule
			$\Lambda=300$  &  4.86 & 92.25 & 2.89 & 12.6\\
			$\Lambda=400$  &  6.65 & 89.76 & 3.59 & 12.3\\
			$\Lambda=600$  & 10.14 & 85.43 & 4.43 & 12.1\\
			$\Lambda=800$  & 13.44 & 81.70 & 4.86 & 11.9\\
			$\Lambda=1000$ & 16.54 & 78.39 & 5.07 & 11.8\\
			\midrule
			$B=0.01$~MeV &  4.15 & 94.07 & 1.79 & 31.8\\
			$B=0.04$~MeV &  7.90 & 88.66 & 3.44 & 15.9\\
			$B=0.07$~MeV & 10.14 & 85.43 & 4.43 & 12.1\\
			$B=0.12$~MeV & 12.78 & 81.59 & 5.62 & 9.2\\
			$B=0.20$~MeV & 15.77 & 77.25 & 6.98 & 7.2\\
			\bottomrule
		\end{tabular}
		
	\end{table}
	
	The molecular size scales as $1/(\sqrt2\gamma)$, and for a shallow state the bare-state probability is small, as expected from Weinberg's compositeness argument~\cite{Weinberg1965,Baru2010}; the model-space value $P_C\sim5$--$16\%$ is therefore not in conflict with the dynamics, but it is not an independent confirmation, since $Z$ depends on $\Lambda$ and on the assumed absence of a direct meson--meson attraction. Adding such an attraction at fixed $B$ would reduce $Z$ further, so the values in Tables~\ref{tab:dyn_delta3} and \ref{tab:dyn_lambda} are upper estimates within this class of models.

	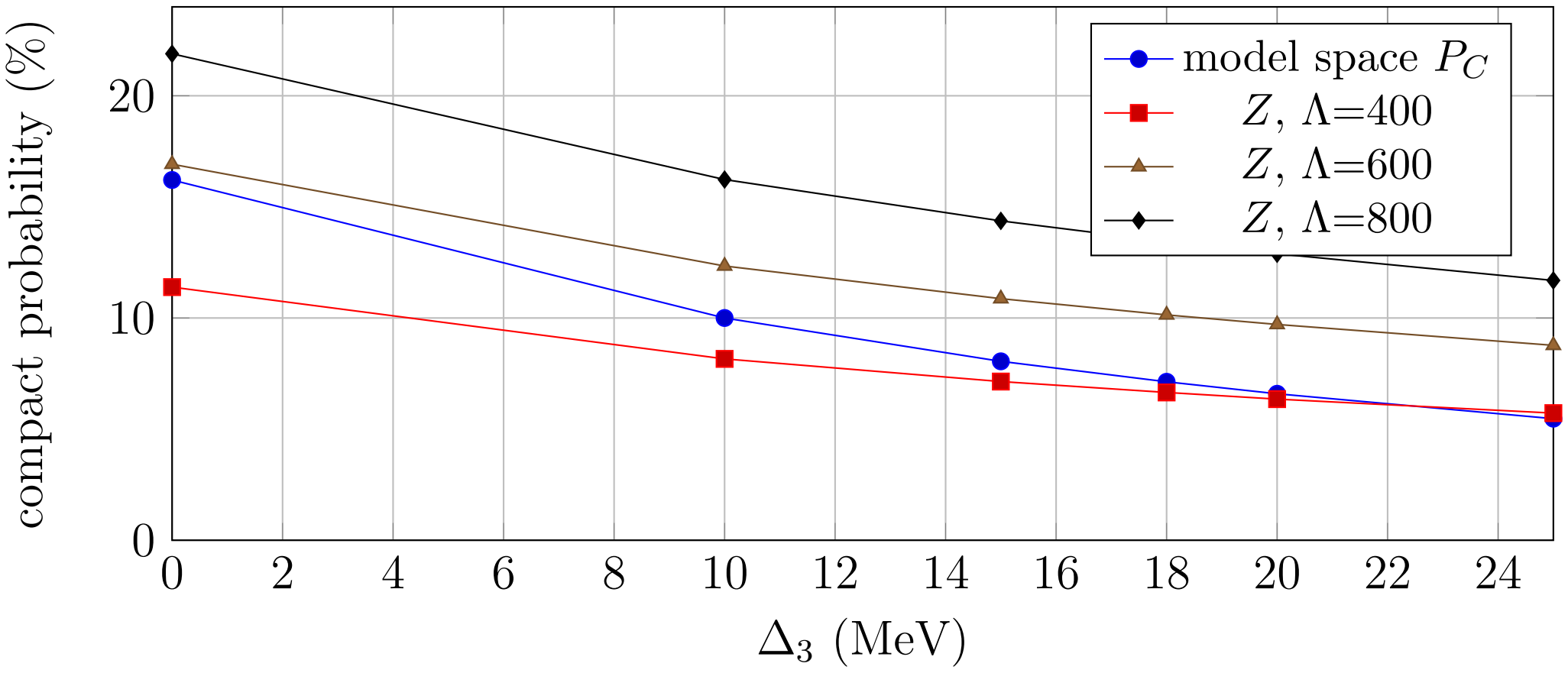
\begin{figure}[ht]
		
		\centering
		
		\begin{tikzpicture}
			\begin{axis}[
				width=0.82\linewidth,height=6.2cm,
				xlabel={$\Delta_3$ (MeV)},ylabel={compact probability (\%)},xmin=0,xmax=25,ymin=0,ymax=24,grid=major,mark size=2pt,
				legend style={at={(0.97,0.97)},anchor=north east,font=\small}]
				\addplot+[mark=*] coordinates {(0,16.21) (10,10.00) (15,8.05) (18,7.13) (20,6.59) (25,5.47)};
				\addlegendentry{model space $P_C$}
				\addplot+[mark=square*] coordinates {(0,11.39) (10,8.16) (15,7.14) (18,6.65) (20,6.35) (25,5.72)};
				\addlegendentry{$Z$, $\Lambda{=}400$}
				\addplot+[mark=triangle*] coordinates {(0,16.92) (10,12.34) (15,10.87) (18,10.14) (20,9.71) (25,8.77)};
				\addlegendentry{$Z$, $\Lambda{=}600$}
				\addplot+[mark=diamond*] coordinates {(0,21.89) (10,16.23) (15,14.37) (18,13.44) (20,12.89) (25,11.69)};
				\addlegendentry{$Z$, $\Lambda{=}800$}
			\end{axis}
		\end{tikzpicture}
		
		\caption{Compact probability versus the short-range shift: model-space $P_C$ and dynamical $Z$ for three cutoffs ($B=0.07$~MeV).}
		
		\label{fig:Z}
		
	\end{figure}

	\paragraph{Consequence for the transition diagnostic.}
	
	Substituting $Z$ for $P_C$ in Eq.~(\ref{eq:mixtransition}), $\mu_{X\to Y}=(1.3711+0.9812\,Z)\mu_N$ ($\varepsilon=0$, $\phi=\theta$), gives $1.537$--$1.457\,\mu_N$ for $\Delta_3=0$--$25$~MeV at $\Lambda=600$~MeV, and $1.419$--$1.533\,\mu_N$ for $\Lambda=300$--$1000$~MeV at $\Delta_3=18$~MeV, i.e.\ within a few percent of the model-space values of Table~\ref{tab:results}.

	\section{\texorpdfstring{Radiative decay $X\to D^0\bar D^0\gamma$ and the $D^*$ transition moment}{Radiative decay X to D D gamma and the D-star transition moment}}
	
	\label{sec:radiative}

	\subsection{\texorpdfstring{$D^*\to D\gamma$ as a benchmark of the spin operator}{D-star to D gamma as a benchmark of the spin operator}}

	In the constituent-quark model~(see, e.g., Ref.~\cite{DeRujula1975}), the spin-flip transition moment of a $D^*=c\bar q$ pair is $\mu_{\rm tr}=\mu_c-\mu_{\bar q}$, which for $D^{*0}=c\bar u$ equals $\mu_u+\mu_c=\mu_C$ of Eq.~(\ref{eq:muC}), and the diagonal moment of the spin-$1$, $m=1$ pair $\bar c u$ is $\mu_u-\mu_c=\mu_M$ of Eq.~(\ref{eq:muM}). The channel moments of the model space are therefore the quark-model versions of hadronic quantities, and the constituent transition moment is directly testable: the $V\to P\gamma$ width is
	
	\begin{equation}
		\Gamma_\gamma(D^*\to D\gamma)=\frac{\alpha}{3}\,\frac{k^3}{m_p^2}\left|\frac{\mu_{\rm tr}}{\mu_N}\right|^2,
		\qquad k=\frac{m_{D^*}^2-m_D^2}{2m_{D^*}},
		\label{eq:GammaDstar}
	\end{equation}
	
	with $\mu_{\rm tr}=\mu_c+\mu_u$ for $D^{*0}$ and $\mu_{\rm tr}=\mu_c-\mu_{\bar d}$ for $D^{*+}=c\bar d$. The expression above is the standard nonrelativistic $M1$ vector--pseudoscalar formula~\cite{Godfrey1985,DeRujula1975}. The general $D^*D\gamma$ transition amplitudes have also been studied in QCD sum-rule approaches~\cite{Pullin2021}. We use the low-energy fine-structure constant $\alpha=1/137.036$. The measured $D^*$ quantities are: $\Gamma(D^{*+})=83.3$~keV~\cite{BaBar2013} with branching fractions $\mathcal B(D^0\pi^+)=67.7\%$, $\mathcal B(D^+\pi^0)=30.7\%$, hence $\mathcal B(D^+\gamma)=1.6\pm0.4\%$~\cite{PDG2024}, and $\mathcal B(D^{*0}\to D^0\gamma)=35.3\pm0.9\%$~\cite{PDG2024}. The total $D^{*0}$ width is not measured; isospin symmetry and $p^3$ scaling of the $D\pi$ rate give $\Gamma(D^{*0}\to D^0\pi^0)=36.0$~keV, $\Gamma(D^{*0})=55.6$~keV and $\Gamma(D^{*0}\to D^0\gamma)=19.6$~keV (about $4\%$ uncertainty from the inputs). Table~\ref{tab:Dstar} compares with the constituent-quark values.
	
	\begin{table}[ht]
		
		\centering
		
		\caption{$D^*\to D\gamma$ widths: constituent-quark model~\cite{DeRujula1975} ($m_u=m_d=0.336$, $m_c=1.275$~GeV) versus values derived from data.}
		
		\label{tab:Dstar}
		
		\begin{tabular}{lcccc}
			\toprule
			& $|\mu_{\rm tr}|^{\rm QM}/\mu_N$ & $\Gamma^{\rm QM}$ (keV) & $\Gamma^{\rm data}$ (keV) & $\Gamma^{\rm data}/\Gamma^{\rm QM}$\\
			\midrule
			$D^{*0}\to D^0\gamma$ & 2.352 & 39.3 & $19.6\pm0.8$ & 0.50\\
			$D^{*+}\to D^+\gamma$ & 0.440 & 1.34 & $1.33\pm0.33$ & 1.00\\
			\bottomrule
		\end{tabular}
		
	\end{table}
	
	The constituent-quark model~\cite{DeRujula1975} reproduces the charged width but overestimates the neutral one by a factor $2.0$ (a factor $1.9$ if the recoil factor $E_D/m_{D^*}=0.93$ of the exact phase space, neglected in Eq.~(\ref{eq:GammaDstar}), is included), i.e.\ by about $40\%$ in the transition moment ($|\mu_{\rm tr}|^{\rm eff}=1.66\,\mu_N$ versus $2.35\,\mu_N$). This comparison provides a channel-specific empirical measure of the constituent-model discrepancy for the neutral transition. It is not a universal uncertainty estimate for $\mu_C$ or for all electromagnetic matrix elements. A single rescaling of the light-quark moment, $\mu_u\to0.628\,\mu_u$, reproduces the neutral width but then predicts $\Gamma(D^{*+}\to D^+\gamma)\simeq0.06$~keV, in conflict with the measured $1.33\pm0.33$~keV; no single effective moment fits both. Under this rescaling the channel moments become $\mu_M^{\rm eff}=0.68\mu_N$ and $\mu_C^{\rm eff}=1.66\mu_N$, and the model-space diagnostic at $Z=0.10$ drops from $1.47\mu_N$ to $0.78\mu_N$, i.e.\ by a factor $1.9$.

	\subsection{\texorpdfstring{Width of $X(3872)\to D^0\bar D^0\gamma$}{Width of X(3872) to D D gamma}}

	In the leading spectator-decay approximation~\cite{Hanhart2010,Baru2011}, the neutral-channel component with weight $P_1=P_{D^0\bar D^{*0}}$ decays through $D^{*0}\to D^0\gamma$. This gives the estimate
	
	\begin{equation}
		\Gamma_{\rm spec}(X\to D^0\bar D^0\gamma)\equiv P_1\,\Gamma_\gamma(D^{*0})
		=P_1\,\frac{\alpha}{3}\frac{k^3}{m_p^2}\left|\frac{\mu_{\rm tr}}{\mu_N}\right|^2,
		\qquad k=137.0~{\rm MeV},
		\label{eq:XDDgamma}
	\end{equation}
	
	At the same spectator-decay order, the charged radiative estimate is $P_2\,\Gamma_\gamma(D^{*+})$, and the neutral pionic estimate is $P_1\,\Gamma(D^{*0}\to D^0\pi^0)$. A more complete XEFT treatment of the pionic channel includes $D\pi$ and $D\bar D$ rescattering and studies the pion-energy distribution; it also shows why the line shape can carry information on the binding energy~\cite{Dai2020}. The present spectator estimate isolates the constituent-decay contribution, while the finite-width line shape, interference between charge-conjugate amplitudes, and final-state rescattering are left for a full three-body treatment.
	
	The complex-threshold pole gives $-2\,\mathrm{Im}\,E=51.2$ keV at the reference point. This is consistent with the stable-channel estimates of the two constituent contributions, $47.5$ keV and $3.7$ keV, but is only an internal check of the constant-width model and does not validate the spectator approximation for the radiative differential rate.

	\begin{table}[ht]
		
		\centering
		
		\caption{Leading spectator-decay estimates for radiative and pionic widths (keV); the total pole width is shown separately. Reference point: $\Lambda=600$~MeV, $\Delta_3=18$~MeV, $B=0.07$~MeV. ``Range'' is the minimum and maximum over $\Lambda=300$--$1000$~MeV, $B=0.01$--$0.2$~MeV and $\Delta_3=0$--$25$~MeV varied one at a time. The data-calibrated moment uses $\Gamma_\gamma(D^{*0})=19.6$~keV; the quark-model moment uses $\mu_{\rm tr}=\mu_C$.}
		
		\label{tab:radiative}
		
		\begin{tabular}{lcc}
			\toprule
			Quantity & Reference & Range\\
			\midrule
			$\Gamma_{\rm spec}(X\to D^0\bar D^0\gamma)$, data-calibrated moment & 16.7 & 15.1--18.4\\
			$\Gamma_{\rm spec}(X\to D^0\bar D^0\gamma)$, quark-model moment & 33.6 & 30.4--37.0\\
			$\Gamma_{\rm spec}(X\to D^0\bar D^0\pi^0)$ & 30.8 & 27.8--33.9\\
			$\Gamma_{\rm spec}(X\to D^+D^-\gamma)$ & 0.06 & 0.02--0.09\\
			$-2\,{\rm Im}\,E$ (from $D^*$ decays) & 51.2 & 47.4--53.8\\
			\bottomrule
		\end{tabular}
		
	\end{table}

	Using $P_1=0.854273$ and $\Gamma(D^{*0}\to D^0\gamma)=19.6$ keV gives $\Gamma_{\rm spec}=16.74$ keV, quoted as $16.7$ keV. The $15.1$--$18.4$ keV interval reflects the parameter variation listed in Table~\ref{tab:radiative}; it is not a complete theoretical uncertainty. The input uncertainty of the $D^{*0}\to D^0\gamma$ width is about $4\%$. Because the binding energy is comparable to the $D^{*0}$ width, a controlled prediction beyond spectator-decay order would require the finite-width three-body amplitude, including the relevant interference and final-state interactions. These effects are not calculated here, so no additional numerical truncation error is assigned. At spectator-decay order the ratio $\Gamma_{\rm spec}(X\to D^0\bar D^0\gamma)/\Gamma_{\rm spec}(X\to D^0\bar D^0\pi^0)=\Gamma_\gamma/\Gamma_{\pi^0}(D^{*0})\simeq0.55$ is independent of $P_1$. Since $P_1=1-Z-P_2$, the width is only weakly sensitive to the compact fraction: over the one-at-a-time variations of Table~\ref{tab:radiative}, where $Z$ ranges from $4.2\%$ to $16.9\%$, it changes by about $-10\%$ to $+10\%$ relative to the reference value, and setting $Z=0$ at fixed $P_2$ would raise it only from $16.7$ to $18.7$~keV. An absolute measurement at the ten-percent level would therefore test the neutral $D^{*0}\bar D^0$ component rather than discriminate compact from molecular content.

	\subsection{Comparison with experiment}

	The $D^*D\gamma$ vertex input in Eq.~(\ref{eq:XDDgamma}) is calibrated to measured $D^*$ quantities, while $P_1$ is model-dependent. The resulting width is a leading spectator-decay estimate; the comparison with experiment is subject to the limitations stated above.
	
    (i) The 2026 Particle Data Group (PDG) listing quotes a full-width average $\Gamma_X=1.19\pm0.21$~MeV and a $D^0\bar D^0\pi^0$ fraction of $(55^{+28}_{-18})\%$~\cite{PDG2026}. It also lists a $T$-matrix pole with $\operatorname{Im}E_{\rm pole}=-0.19$~MeV, corresponding to a central pole-width scale $\Gamma_{\rm pole}=-2\operatorname{Im}E_{\rm pole}=0.38$~MeV. These are distinct width characterizations and should not be interchanged. Multiplying the tabulated three-body fraction by either width gives only indicative scales (about $0.65$~MeV using the full-width average, or $0.21$~MeV using the pole-width central value); neither product is a partial width extracted from a single common amplitude analysis. The PDG separately lists the quasi-two-body $D^{*0}D^0$ mode, which is the resonant substructure of the same $D^0\bar D^0\pi^0$ final state and must not be counted as an additional disjoint final state. The present value, $30.8$~keV, is instead the leading spectator contribution obtained by weighting the constituent $D^{*0}\to D^0\pi^0$ width by the neutral-channel probability. It is not an integrated prediction for the inclusive three-body line shape. LHCb has independently illustrated the importance of the line-shape convention: for the $J/\psi\pi^+\pi^-$ channel, a Breit--Wigner fit and a Flatt\'e-inspired description yield substantially different width descriptors, with the latter reporting an FWHM of about $0.22$~MeV~\cite{LHCb2020}. This FWHM is not the pionic partial width. A quantitative comparison of the spectator estimate with the inclusive $D^0\bar D^0\pi^0$ data requires a common energy-dependent coupled-channel amplitude incorporating the unstable $D^{*0}$, the three-body cut, charge-conjugate interference, and final-state interactions. The $51.2$~keV value from $-2\operatorname{Im}E$ in the present constant-width model is an internal constituent-channel pole width, not the measured total width of $X(3872)$.
	
	(ii) BESIII observed $X(3872)\to D^{*0}\bar D^0+{\rm c.c.}$ at $7.4\sigma$, confirming a large $D\bar D^*$ coupling, and reported no evident signal for $X\to\gamma D^+D^-$~\cite{BESIII2020}, consistent with the model’s spectator-decay estimate of $0.06$~keV; BESIII also reported ratios of the three-body modes $\gamma D^0\bar D^0$ and $\pi^0D^0\bar D^0$ (non-resonant, i.e.\ outside the $D^{*0}$ contribution considered here) to $\pi^+\pi^-J/\psi$.
	
	(iii) A direct comparison of $\Gamma(X\to D^0\bar D^0\gamma)$ with data requires an absolute normalization of the $D^{*0}\bar D^0$ lineshape, which is distorted near threshold, so we do not quote a numerical comparison. Within the spectator-decay approximation, the ratio $0.55$ and the width estimate $\simeq16.7$~keV can be confronted with future measurements; a controlled comparison requires the finite-width three-body line shape and absolute normalization.

	\subsection{What is not computed}

	The $E1$ decays $X\to J/\psi\gamma$ and $X\to\psi(2S)\gamma$, for which the ratio $1.67\pm0.21\pm0.12\pm0.04$ of Eq.~(\ref{eq:LHCbratio}) has been measured, are not computed here: they involve an $E1$ operator, the $c\bar c$ wave functions and the $c\bar c$ content of the short-distance part of $X$, none of which the present model specifies. In this model the compact probability $Z$ only sets the normalization of whatever short-distance amplitude is assumed.

	\section{Discussion and limitations}
	
	\label{sec:discussion}

	The central point of the reformulation is the separation of electromagnetic and color dynamics. The three-body interaction is not inserted into the electromagnetic operator and does not generate a color-changing magnetic transition. Instead, it shifts the compact diagonal entry of the Hamiltonian and modifies the mixing angle. The resulting chain is
	
	\begin{equation}
		\Delta_3\;\longrightarrow\;\theta\;\longrightarrow\;P_C\;\longrightarrow\;\mu_{X\to Y}.
		\label{eq:chain}
	\end{equation}

	\paragraph{Relative size of neglected effects.}
	
	The scale analysis in Sec.~\ref{subsec:pc} shows that $\gamma^2/m_D^2\sim4\times10^{-5}$ estimates only the relativistic kinematic correction at the neutral long-distance binding scale. Because $\kappa_2/m_\pi$ is close to unity, the omitted hadronic effects have not been assigned a universal $10\%$ truncation uncertainty. Regulator variation and the empirical comparison of $D^*\to D\gamma$ widths quantify two distinct sensitivities, but neither replaces a calculation of pion exchange and the $D\bar D\pi$ cut. The constituent-quark operator overestimates the neutral radiative width by a factor of about two (roughly a $40\%$ difference in the transition moment) while reproducing the charged width; this is a channel-dependent model discrepancy, not a universal error bar for all magnetic matrix elements.

	\paragraph{Scope of the molecular and compact channels.}
	
	In the model space, $P_C$ is a probability in the chosen two-state basis; in the dynamical realization it is the bare-state probability $Z$, which for a shallow state is constrained to be small by the large molecular radius (Weinberg's argument~\cite{Weinberg1965,Baru2010}), and its value depends on the regulator $\Lambda$ through the effective range. The common-angle closure $\phi=\theta$ and the choice $\varepsilon=0$ are further explicit limitations of the diagnostic: a complete calculation would determine the $C$-even and $C$-odd sectors, and the color--space overlap of the channels, from the same dynamics.

	\paragraph{Relation to radiative observables.}
	
	The static magnetic moment of $X(3872)$ vanishes by $C$ parity. The measured decays $X\to J/\psi\gamma$ and $X\to\psi(2S)\gamma$ connect a $P=+$ initial state to $P=-$ final states and are therefore electric-dipole ($E1$) transitions; they are not governed by the spin-magnetic moment studied here and $\mu_{X\to Y}$ must not be matched to them. We have not computed them: their amplitudes require an $E1$ operator, the $c\bar c$ wave functions of $J/\psi$ and $\psi(2S)$, and the $c\bar c$ content of the short-distance part of $X$, which the present model does not specify. The $M1$ decay that the model does determine is $X\to D^0\bar D^0\gamma$ (Sec.~\ref{sec:radiative}). For a transition to a physical $C$-odd, $P$-even state $f$ with moment $\mu^{\rm phys}_{X\to f}=\mathcal O_f\,\mu_{X\to Y}$, the leading width for $J_X=J_f=1$ and $\mu_{X\to f}\equiv\langle f,M{=}1|\hat\mu_z|X,M{=}1\rangle$ is
	
	\begin{equation}
		\Gamma_{M1}(X\to f\gamma)=\frac{2\alpha}{3}\,\frac{k_\gamma^3}{m_p^2}
		\left|\frac{\mu^{\rm phys}_{X\to f}}{\mu_N}\right|^2,
		\qquad
		k_\gamma=\frac{M_X^2-M_f^2}{2M_X}.
		\label{eq:M1width}
	\end{equation}
	
	This follows from $\Gamma=\tfrac43k_\gamma^3\,\overline{|\langle f|\hat\mu|X\rangle|^2}$ in Gaussian units with the Wigner--Eckart theorem for $J=1\to1$, and reduces to the familiar $\Gamma(\Sigma^0\to\Lambda\gamma)=\alpha k_\gamma^3\mu_{\Sigma\Lambda}^2/(\mu_N^2m_p^2)$ for the spin-$\tfrac12$ analogue. We verified numerically, on the full $M=\pm1,0$ multiplets of $|M_+\rangle$ and $|M_-\rangle$ in the $16$-dimensional spin space, that the initial-state average and final-state sum of $|\langle f|\hat\mu_a|i\rangle|^2$ equals $2\mu_M^2$, which is the group-theory factor used, and, as an external check of the normalization, that the same formula gives $\Gamma(\Sigma^0\to\Lambda\gamma)=8.9$~keV for $\mu_{\Sigma\Lambda}=1.61\,\mu_N$, in agreement with the measured $\Sigma^0$ lifetime. Equation~(\ref{eq:M1width}) is a leading-order, long-wavelength expression: it neglects the recoil factor $E_f/M_X$ and assumes that $k_\gamma$ times the size of the system acting as the magnetic source is small, which is satisfied for the $M1$ transition of a single $D^*$ constituent but not for an extended molecular wave function, whose spatial overlap with the final state is contained in $\mathcal O_f$. No experimentally established $1^{+-}$ partner of $X(3872)$ exists. Moreover, some spin-partner analyses place the corresponding $1^{+-}$ level above the $1^{++}$ state, although the result is framework dependent~\cite{BraatenBruschini2025,Brambilla2025,Baru2016}. For example, the Born--Oppenheimer effective-field-theory analysis of Ref.~\cite{Brambilla2025} (arXiv:2411.14306) predicts a $1^{+-}$ state in the lowest $c\bar c$ tetraquark multiplet at $3.957(11)$~GeV, i.e.\ about $85$~MeV above $X(3872)$. If $M_f>M_X$, then $k_\gamma=(M_X^2-M_f^2)/(2M_X)$ is negative and the real-photon decay $X\to f\gamma$ is kinematically forbidden; Eq.~(\ref{eq:M1width}) is then not a physical decay-width prediction. If a lower physical $1^{+-}$ state were established, the rate would additionally require its wave-function overlap $\mathcal O_f$. In the present work Eq.~(\ref{eq:M1width}) is therefore a conditional relation illustrating how a transition matrix element would enter a permitted radiative process, not a proposed presently accessible decay channel. If instead an established $1^{+-}$ state lay above $X(3872)$, the inverse transition $f\to X\gamma$ would be kinematically allowed and governed by the same matrix element, with photon momentum $k_\gamma=(M_f^2-M_X^2)/(2M_f)$ (the recoil denominator is the mass of the decaying state), subject to competition from strong decays of $f$; this is not pursued here. For $M_f=3.957$~GeV this gives $k_\gamma\simeq84$~MeV.

	\paragraph{Relation to the BESIII coupled-channel analysis.}
	A useful external benchmark is the BESIII coupled-channel analysis of the $\chi_{c1}(3872)$ line shape in the $D^0\bar D^0\pi^0$ and $\pi^+\pi^-J/\psi$ channels~\cite{BESIII2024}. In a stable-$D^*$ effective-range reduction, that analysis reports $a=(-16.5^{+7.0}_{-27.6}{}^{+5.6}_{-27.7})$ fm and $r_e=(-4.1^{+0.9}_{-3.3}{}^{+2.8}_{-4.4})$ fm, and discusses Weinberg-type estimates of a compact component at the level of roughly $Z\sim0.1$--$0.2$. These estimates have large statistical and systematic uncertainties and depend on the stable-channel reduction and compositeness prescription; they are not direct, model-independent measurements of a bare-state probability. Their order of magnitude is compatible with the reference value in the present regulated model, but this agreement is only qualitative and does not validate our cutoff-dependent $Z$. The full BESIII amplitude contains the unstable $D^{*0}$ and coupled-channel energy dependence. We therefore do not combine its quoted effective-range coefficients with its full complex pole positions to manufacture a pole residue: those quantities belong to different levels of approximation. A residue comparison would require reconstructing the same analytically continued full denominator and matching the amplitude normalization, neither of which is supplied by the truncated effective-range parameters alone.

	\subsection{Remaining limitations}
	
	\label{subsec:scope}
	
	The dynamical realization is an $S$-wave, isoscalar-coupling model with a Gaussian regulator and a single compact bare state. Explicit pion exchange and $S$--$D$ mixing, the energy dependence of the short-range kernel, and the $D\bar D\pi$ three-body cut are established ingredients of more complete coupled-channel treatments~\cite{Baru2016,Kalashnikova2013,Baru2010,Hanhart2011,Baru2011,Hanhart2010}. Including these mechanisms would sharpen the quantitative description of the pionic line shape. The model-space parameters $\phi$ and $\varepsilon$ also offer clear targets for future dynamical constraints. Within the present scope, the radiative result for $X\to D^0\bar D^0\gamma$ provides a leading spectator benchmark; a full three-body analysis and the $E1$ charmonium transitions require their respective dynamical amplitudes and wave functions.

	\section{Conclusions}

We have examined the near-threshold structure of $X(3872)$ using two complementary descriptions: a phenomenological model space for molecular--compact spin mixing and a regulated dynamical model in which a bare compact state couples to the neutral and charged $D\bar D^*$ channels. Together, these descriptions connect spin-sensitive electromagnetic matrix elements with the channel composition generated by coupled-channel dynamics.

At the reference dynamical point, $B=0.07$~MeV, $\Lambda=600$~MeV and $\Delta_3=18$~MeV, the stable-channel normalization gives $Z=10.14\%$, $P_1=85.43\%$ and $P_2=4.43\%$, with a complex-pole width of $51.2$~keV. The regulator scan gives $Z=4.9$--$16.5\%$ for $\Lambda=300$--$1000$~MeV. This spread is central to the interpretation: $Z$ is the bare-state probability in the chosen regulated model, not a regulator-independent observable or a direct measurement of field-theoretic compositeness. The large neutral-channel fraction and the approximately $12$~fm molecular radius are consistent with a shallow, predominantly neutral molecular configuration within the assumptions of the model. The numerical compact fraction remains sensitive to the regulator and to the assumed absence of a direct meson--meson interaction.

The model-space matrix element $\mu_{X\to Y}$ characterizes a spin transition from the $C$-even configuration to a hypothetical $C$-odd configuration. It depends on the independently unspecified $C$-odd mixing angle and cross-channel overlap. Consequently, it cannot presently be converted into a unique compact probability or a measured radiative width. The spin-limit values, $1.37\,\mu_N$ and $2.35\,\mu_N$, illustrate a potentially useful contrast, but no experimentally established $1^{+-}$ partner is identified in this work. In particular, this transition diagnostic is distinct from the spectator decay $X\to D^0\bar D^0\gamma$.

Using the measured $D^{*0}\to D^0\gamma$ width, the leading spectator estimate for $X\to D^0\bar D^0\gamma$ is $16.7$~keV, with a parameter spread of $15.1$--$18.4$~keV under the one-at-a-time variations specified above. The corresponding pionic spectator estimate is $30.8$~keV. This quantity isolates the constituent $D^{*0}\to D^0\pi^0$ decay weighted by the neutral-channel probability; it is not the integrated inclusive $D^0\bar D^0\pi^0$ width. The 2026 PDG listing reports both a full-width average and a distinct $T$-matrix pole, together with a broad estimate of the three-body decay fraction~\cite{PDG2026}. Their products provide indicative scales rather than a unique partial-width measurement, and the quasi-two-body $D^{*0}D^0$ entry overlaps with the same three-body final state. Accordingly, the present spectator result is a constituent-level benchmark. A quantitative comparison with the inclusive pionic line shape requires an energy-dependent coupled-channel treatment of the unstable $D^{*0}$, the three-body cut, interference, and final-state interactions. The $51.2$~keV complex-pole width generated by the present constant-width constituent channels is not identified with the measured total width of $X(3872)$.

The BESIII coupled-channel analysis provides an important external reference. Its stable-channel effective-range analysis yields a compact-component estimate of order $0.1$--$0.2$, but with large uncertainties and under a specified compositeness prescription~\cite{BESIII2024}. This is qualitatively compatible with the reference value found here, while not constituting an independent confirmation. We have not extracted a pole residue from the BESIII fit: the truncated effective-range parameters cannot consistently be differentiated at the full complex pole without reconstructing the full energy-dependent amplitude and matching its normalization.

Taken together, the two descriptions provide a coherent account of the structural information accessible in the present framework. The dynamical calculation favors a predominantly neutral molecular configuration over the regulator range examined, while allowing a smaller compact component whose precise size depends on the short-distance parametrization. The electromagnetic analysis complements this result by separating a spin-transition matrix element in the model space from the constituent $D^{*0}$ radiative decay, for which a data-calibrated spectator estimate can be given. The comparison with BESIII places the inferred compact admixture in the context of current coupled-channel constraints. A quantitative prediction for the full pionic line shape remains a distinct three-body problem; it is not needed to establish the principal structural result of the present two-channel analysis.
\section*{Declaration of competing interest}
	
	The authors declare that they have no known competing financial interests or personal relationships that could have appeared to influence the work reported in this paper.

\end{document}